# Voltage-Controlled Tunneling Electroresistance in Symmetric Sliding Ferroelectric Tunnel Junctions

Kai Huang, Omar Taha, and Evgeny Y. Tsymbal[*]

*Department of Physics and Astronomy & Nebraska Center for Materials and Nanoscience, University of Nebraska-Lincoln, Lincoln, Nebraska 68588-0299, USA*

**Abstract:** Ferroelectric tunnel junctions (FTJs) commonly rely on inequivalent electrodes or interfaces to convert polarization reversal into a conductance contrast. Here we use density-functional theory combined with nonequilibrium Green-function transport calculations to demonstrate finite-bias tunneling electroresistance (TER) in a structurally symmetric graphene/polar bilayer *h*-BN/graphene junction. Although spatial inversion enforces identical linear-response conductances for opposite polarization states, their nonlinear currents differ at finite bias. For undoped electrodes, the calculated TER changes sign near 0.6 V and reaches approximately 350% at 1 V. Symmetric electron doping enhances the tunneling current, induces negative differential conductance, and reverses the high-bias TER sign without breaking junction symmetry. A WKB tunneling model reveals that these effects originate from the interplay between polarization-dependent barrier transparency and bias-dependent spectral matching of the graphene electrodes. These results identify bias voltage and electrode carrier density as complementary controls of nonlinear ferroelectric transport, with nondestructive readout contingent on maintaining the polarization state under bias.

* Correspondence: tsymbal@unl.edu

## 1. Introduction

A ferroelectric tunnel junction (FTJ) consists of two conducting electrodes separated by an ultrathin ferroelectric barrier. Switching between its two remanent polarization states can change the tunneling conductance, enabling nondestructive electrical readout of a nonvolatile resistance state [1–5]. The FTJ concept was anticipated by the polar-switch proposal [6], while the microscopic picture was established by electrostatic models of incomplete polarization-charge screening, resulting in the barrier-profile modulation, followed by first-principles calculations of interface-controlled transmission [7–10]. Landmark experiments then demonstrated polarization-controlled tunneling and large tunneling electroresistance (TER) in oxide junctions [11–14]. This combination of electrical writing and nondestructive resistive readout has enabled nonvolatile memory [14], neuromorphic devices [15–17], and reconfigurable logic-in-memory [18].

Conventional FTJs rely on inequivalent interfaces to produce TER. Differences in electrode screening, interface termination, local bonding, strain, or doping cause polarization reversal to modify the tunnel-barrier profile or interface transmission [1,3,7,8,11,12]. In an ideal symmetric junction, spatial inversion maps the two polarization states onto one another, enforcing equal linear-response conductances. At finite bias, however, inversion also reverses the voltage, so symmetry requires $I(P,V) = -I(-P,-V)$, allowing $I(P,V) \neq I(-P,V)$. A finite TER can therefore emerge at nonzero bias even in a junction with identical electrodes and symmetry-equivalent interfaces, as demonstrated by first-principles studies [19].

Two-dimensional van der Waals (vdW) heterostructures provide a platform for studying this finite-bias response by combining electronically tunable electrodes with an atomically thin polar barrier. Graphene is particularly attractive as an electrode because its density of states varies strongly near the Dirac point, where its quantum capacitance is small [20,21]. As a result, bias-induced charge redistribution can substantially shift the relative energies of the Dirac points in the two electrodes, changing the spectral overlap of states available for tunneling.

Two-dimensional ferroelectrics with out-of-plane polarization provide a natural choice for the tunnel barrier. In intrinsic layered ferroelectrics such as $\alpha$-$In_2Se_3$ and $CuInP_2S_6$, out-of-plane polarization arises from ionic displacements within the layers [22–24]. Calculations have predicted giant TER in FTJs with $In_2Se_3$ barriers [25,26]. The more recent discovery of sliding ferroelectricity showed that stacking two nonpolar layers can generate an out-of-plane polarization that reverses when one layer slides relative to the other [27,28]. Parallel-stacked bilayer hexagonal boron nitride (*h*-BN) exemplifies this mechanism at room temperature [29–31]. Experiments have also demonstrated ultrafast electrical switching with endurance beyond $10^{11}$ cycles [32]. Vertical graphene/bilayer *h*-BN/graphene junctions have also demonstrated gate-tunable TER [33].

In graphene-based FTJs, the voltage across the junction tunes the overlap of electronic states available for tunneling. As illustrated in Figs. 1a,c, the applied bias shifts the Dirac spectra of the two graphene electrodes relative to one another, changing their overlap within the bias window in both undoped and equally doped junctions. The polar *h*-BN barrier makes tunneling sensitive to voltage polarity, yielding unequal current magnitudes at opposite biases (Fig. 1b). Spatial inversion symmetry of the FTJ relates polarization reversal to bias reversal, so this current asymmetry yields different current magnitudes for opposite polarization states at a fixed voltage, producing finite-bias TER.

In this work, we use first-principles quantum-transport calculations to investigate a symmetric lateral graphene/polar bilayer *h*-BN/graphene junction (Fig. 1d). We demonstrate the emergence of finite-bias TER in the FTJs with equal electrode doping and symmetry-equivalent interfaces. We show that the interplay between the polar barrier and the bias-dependent overlap of graphene states governs the nonlinear conductance and TER, while equal electron doping of both electrodes tunes this response without breaking junction symmetry. These results identify bias voltage as a means of controlling TER in symmetric graphene-based FTJs.

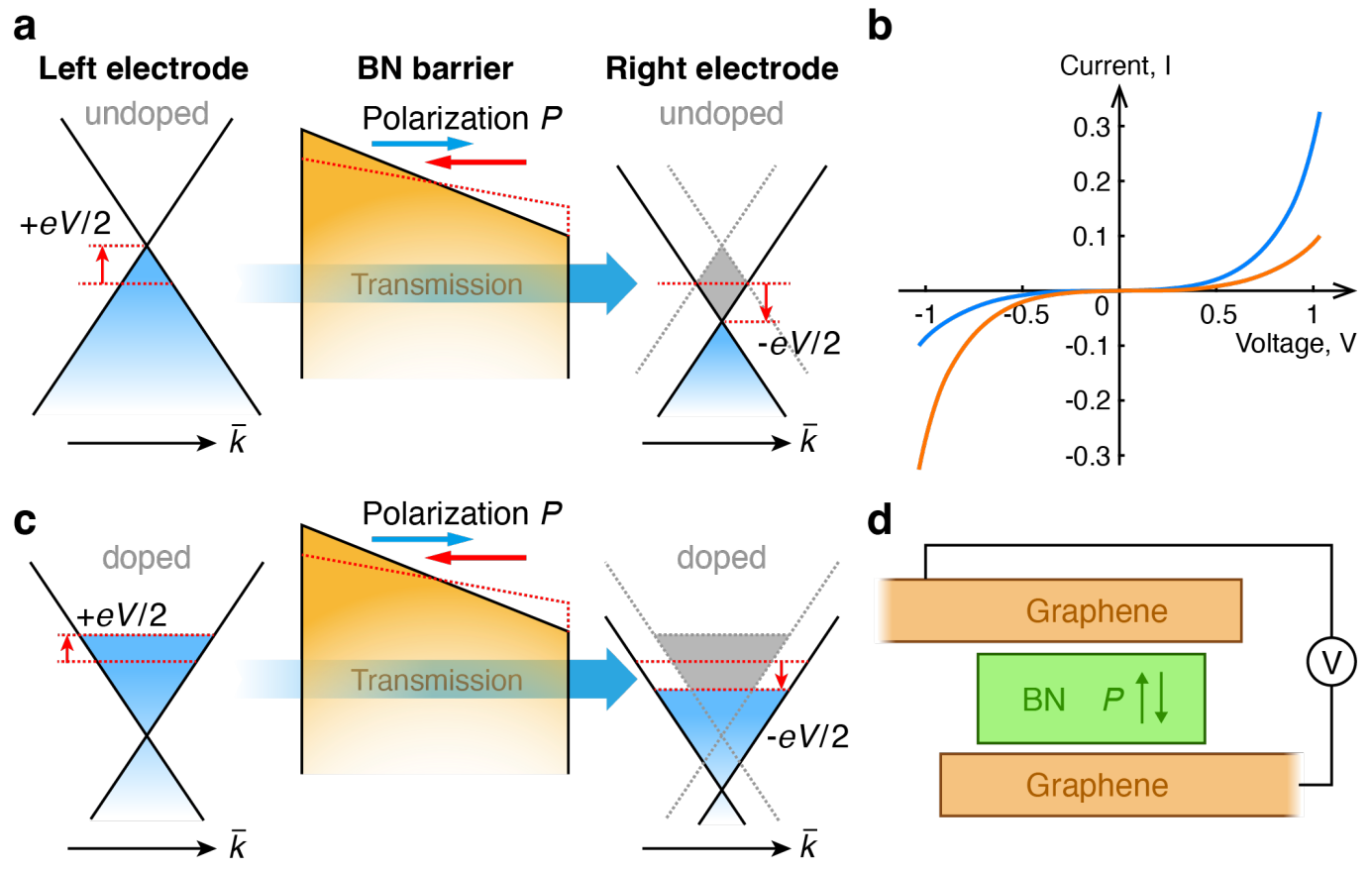

**Fig. 1 | Device concept and qualitative tunneling picture. a,c,** Schematics of tunneling between the bias-shifted Dirac spectra of the left and right graphene electrodes through a polar bilayer *h*-BN barrier for undoped (**a**) and doped (**c**) electrodes. The shaded regions indicate the spectral overlap available for tunneling within the bias window. **b,** *I–V* characteristics of the undoped junction calculated using a simple WKB model for $P_{\uparrow}$ (blue) and $P_{\downarrow}$ (orange), illustrating unequal current magnitudes at opposite bias polarities. **d,** Schematic of the lateral graphene/polar bilayer *h*-BN/graphene junction with out-of-plane barrier polarization.

## 2. Computational Methods

Structural and electronic band-structure calculations were performed using the Vienna *Ab initio* Simulation Package (VASP) [34,35] with projector-augmented-wave (PAW) potentials and the Perdew-Burke-Ernzerhof (PBE) generalized gradient approximation [36]. A plane-wave cutoff of 500 eV, an electronic convergence tolerance of $10^{-7}$ eV, and a force criterion of $10^{-3}$ eV/Å were used. Representative device supercells were sampled with a reciprocal-space density equivalent to approximately a $1 \times 20 \times 1$ *k*-point grid and included at least 20 Å of vacuum. A DFT-D3 dispersion correction [37] was included to account for van der Waals interactions.

The lateral FTJ (Fig. 2c) was constructed using the relaxed structures with the lowest interface energies for the two opposite out-of-plane polarization states of parallel-stacked bilayer *h*-BN (Figs. 2a,b) [38]. The device consists of two monolayer graphene electrodes that overlap across the bilayer *h*-BN tunnel barrier. The upper electrode extends semi-infinitely to the left and the lower electrode to the right, so current flows laterally along the graphene electrodes and tunnels vertically through the barrier in the overlap region. The transport direction is along $[1\bar{1}0]$, while the junction is periodic along the orthogonal in-plane direction [110]. The imposed common in-plane lattice constant of 2.49 Å sets the device period transverse to transport. Along the transport direction, the central region spans 62.64 Å, including a 12.93 Å constrained electrode segment on each side. The active overlap extends 24.43 Å along this direction. The tunneling area $A$ is given by the product of the overlap length and the transverse period, and the current density is defined as $J = I/A$.

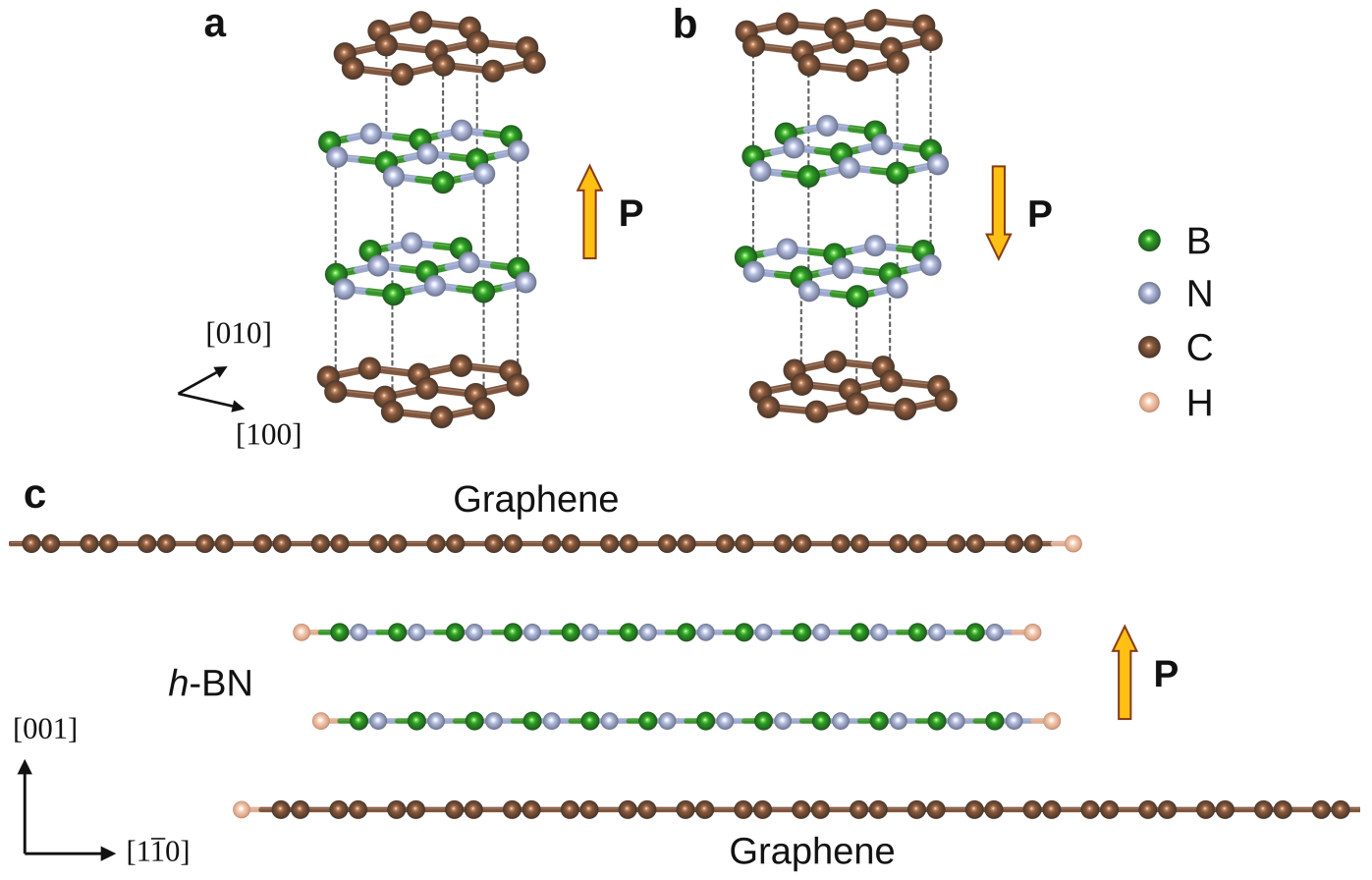

**Fig. 2 | Atomic structure of the graphene/bilayer *h*-BN/graphene FTJ. a,b,** Atomic stacking in the junction overlap region for upward (**a**) and downward (**b**) polarization. Dashed lines connect atoms that lie directly above one another in different layers. **c,** Side view of the junction in the upward-polarized state. The top and bottom graphene electrodes extend to the left and right, respectively, and overlap across the bilayer *h*-BN tunnel barrier. Exposed graphene and *h*-BN edges are passivated with hydrogen. Yellow arrows indicate the polarization direction.

To suppress localized electronic states associated with dangling bonds at the finite edges of the FTJ and minimize their contributions to transport, we passivated the exposed C, B, and N edge bonds with hydrogen [39]. This approach is supported by the experimental demonstration of preferential edge hydrogenation of graphene nanoribbons under controlled atomic-hydrogen exposure [40]. The graphene/*h*-BN interface registries were chosen such that the two polarization states are related by spatial inversion. Although polarization reversal may favor different interface registries upon structural relaxation, we excluded such changes to isolate the intrinsic finite-bias TER in a junction with identical electrodes and symmetry-equivalent interfaces.

Finite-bias transport through this junction was calculated using QuantumATK [41] within the PBE approximation, with the software-default elemental LCAO basis and pseudopotential combinations and the nonequilibrium Green-function (NEGF) formalism [42]. Self-consistent device calculations used a $36 \times 1 \times 240$ *k*-point grid, an 80 Hartree density-mesh cutoff, and Fermi–Dirac occupations at 300 K. Electric current was evaluated for both polarization states at bias voltages $V = V_{\mathrm{R}} - V_{\mathrm{L}}$ from −1 to 1 V in 0.1 V increments, where $V_{\mathrm{R}}$ and $V_{\mathrm{L}}$ are the voltages applied to the right and left electrodes, respectively. Electron or hole doping was introduced using the atomic compensation charge method [43], in which the neutral atomic reference densities of carbon atoms in the graphene electrodes were rescaled to account for a prescribed excess or deficit of electrons per atom. Equal electrode doping and symmetry-equivalent graphene/*h*-BN interfaces were maintained to isolate the intrinsic bias-dependent response of the junction.

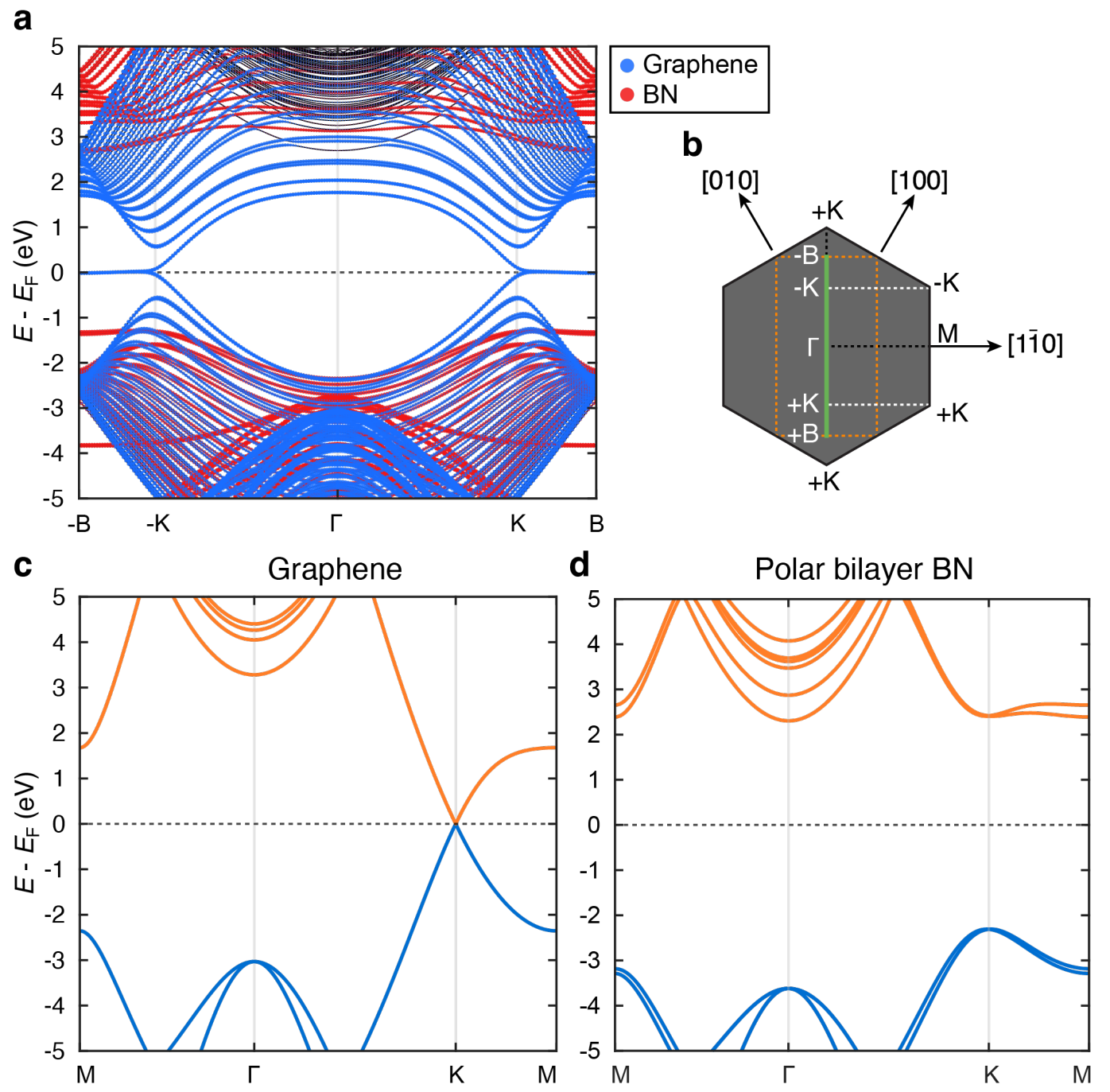

**Fig. 3 | Structure and electronic states of the graphene/polar bilayer *h*-BN/graphene FTJ. a,** Orbital-projected band structure of the complete device. C- and BN-projected weights are shown in blue and red, respectively. **b,** Primitive Brillouin zone (gray hexagon) and folded one-dimensional Brillouin zone (green line) perpendicular to the $[1\bar{1}0]$ transport direction of the FTJ device. **c**,**d,** Band structures of freestanding monolayer graphene (**c**) and polar bilayer *h*-BN (**d**) along the high-symmetry paths.

## 3. Results and Discussion

### 3.1. Structure and Electronic States

The relaxed lattice constants are 2.47 Å for graphene and 2.49 Å for bilayer *h*-BN. The common in-plane lattice constant of 2.49 Å therefore imposes approximately 0.87% tensile strain on graphene. The stacking order scan places B above a C site and N at the center of a graphene hexagon at the selected interface (Figs. 2a,b). The calculated polarization of polar bilayer *h*-BN is 2.25 pC/m, corresponding to an unscreened electrostatic step of approximately 0.25 V. This value of polarization is in excellent agreement with the experimentally inferred value [29].

Figure 3b illustrates the Brillouin-zone folding associated with the FTJ supercell. Repetition of the primitive graphene and *h*-BN cells into the scattering segment contracts the Brillouin zone and folds the constituent bands. For transport along the $[1\bar{1}0]$ direction, the K and K′ valleys in the primitive cell project to two distinct points along the reduced one-dimensional path, so two Dirac crossings are resolved. For transport along [110], however, the two valley projections coincide and appear as a single Dirac crossing.

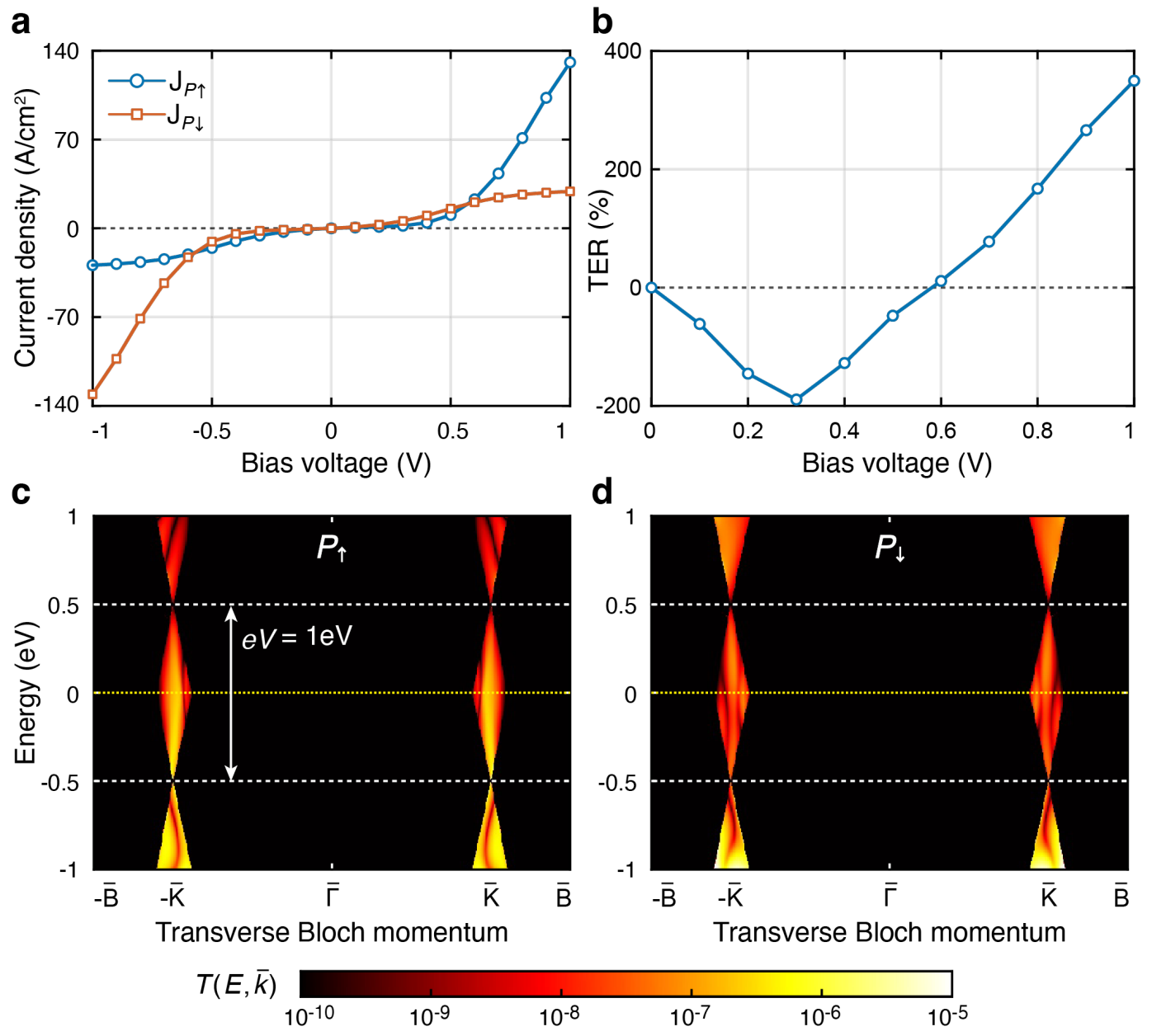

**Fig. 4 | Finite-bias transport of the undoped FTJ. a,** Current density across the FTJ for the two polarization states, $P_\uparrow$ and $P_\downarrow$. The two curves are related by $J(P_\uparrow, V) = -J(P_\downarrow, -V)$. **b,** TER ratio at positive bias-voltage $V$. **c**,**d,** Energy- and transverse-momentum ($\bar{k}$)-resolved transmission spectra for $P_\uparrow$ and $P_\downarrow$ states at $V = 1$ V. The white horizontal dashed lines delimit the 1 eV energy window and the yellow dotted line marks the zero-bias Fermi level.

Figure 3a shows the orbital-projected band structure of the complete device, with C- and BN-projected weights indicated in blue and red, respectively. States near the Fermi level are predominantly graphene-derived, whereas BN-derived states lie farther from it, consistent with the isolated graphene and polar bilayer *h*-BN bands shown in Figs. 3c and 3d [44].

### 3.2. Bias Dependence of the Tunneling Electroresistance

Figure 4a shows the calculated current density as a function of bias voltage for polarization-up ($P_\uparrow$) state and the symmetry-related curve for the polarization-down ($P_\downarrow$) state, as dictated by $J(P_\uparrow, V) = -J(P_\downarrow, -V)$. At a fixed nonzero bias, the two states exhibit markedly different current magnitudes, demonstrating voltage-dependent TER. We use Equation (1) to define the TER ratio,

$$\text{TER} = \frac{J(P_\uparrow) - J(P_\downarrow)}{\min(|J(P_\uparrow)|, |J(P_\downarrow)|)} \times 100\%, \tag{1}$$

and plot it in Fig. 4b as a function of voltage $V$.

At low positive bias, the current density increases for both polarization states as the tunneling window widens (Fig. 4a). In this regime, the steeper barrier profile for downward polarization is associated with larger current density, so $J_{P\downarrow} > J_{P\uparrow}$ and the TER is negative (Fig. 4b). The current densities cross near 0.6 V, where the TER changes sign. At higher positive bias, $J_{P\uparrow}$ grows more rapidly than $J_{P\downarrow}$. For $P_\uparrow$, bias-induced charge redistribution reduces the electrostatic potential difference between the graphene sheets, bringing their Dirac cones closer to alignment. This increases the overlap between occupied states in one electrode and empty states in the other at the same energy and conserved transverse momentum $\bar{k}$. For $P\downarrow$, the potential difference increases, shifting the cones farther apart and limiting the current increase despite the widening tunneling window. At negative bias, the roles of the two polarization states are reversed, as required by spatial inversion symmetry.

Figures 4c,d show the transmission spectra $T(E, \bar{k})$ at $V$ = 1 V, resolved in electron energy $E$ and conserved transverse momentum $\bar{k}$. In the Landauer formalism [42], the current is obtained by integrating these spectra over $\bar{k}$ and $E$, with the energy integral weighted by the difference in electrode occupations. In the symmetric bias convention, the electrode electrochemical potentials $E_F \pm eV/2$ mark the boundaries of the 1 eV tunneling window (white lines in Figs. 4c,d), which matches the energy span of the central diamond in Fig. 1a. Greater integrated transmission within this window in Fig. 4c accounts for the larger $J_{P\uparrow}$ and the positive TER at 1 V.

### 3.3. Effect of Electrode Doping

We next investigate electron doping of the graphene electrodes, which is expected to modify polarization-charge screening and thereby affect the tunneling barrier profile and voltage-dependent TER. To preserve junction symmetry, we consider equally doped graphene electrodes with symmetry-equivalent interfaces. Figure 5 shows the calculated transport characteristics for a relatively high electron doping concentration of 3% (0.03 electron per C atom), which shifts the electrode Fermi level approximately 0.94 eV above the graphene Dirac point. As seen in Fig. 5a, the current density initially increases with bias for both polarization states, reaches a maximum between 0.2 and 0.4 V, and then decreases, exhibiting negative differential conductance (NDC). This behavior contrasts with the predominantly monotonic increase in current observed in the undoped junction (Fig. 4a). Furthermore, electron doping changes the current ordering from $J_{P\uparrow} > J_{P\downarrow}$ to $J_{P\uparrow} < J_{P\downarrow}$, reversing the sign of the high-bias TER compared with the undoped junction (Figs. 4b and 5b). These results demonstrate that symmetric electrode doping provides an additional means of controlling both the magnitude and sign of the voltage-dependent TER without breaking junction symmetry.

Figures 5c,d show the momentum-resolved transmission spectra at $V$ = 0.5 V, while Fig. 1c schematically illustrates the spectral overlap between the electron-doped graphene electrodes. The applied bias separates the electrode electrochemical potentials by $e|V|$. In the zero-temperature limit, only states within this energy window that satisfy the conservation of transverse momentum $\bar{k}$ contribute to the tunneling current. As the bias increases from zero, the widening energy window initially enhances the integrated transmission and hence the current. At higher bias, however, the increasing relative displacement of the graphene Dirac cones reduces the range of transverse momenta available for tunneling (Fig. 1c). This reduction in spectral overlap eventually outweighs the effect of the widening energy window, producing the NDC observed in Fig. 5a [45].

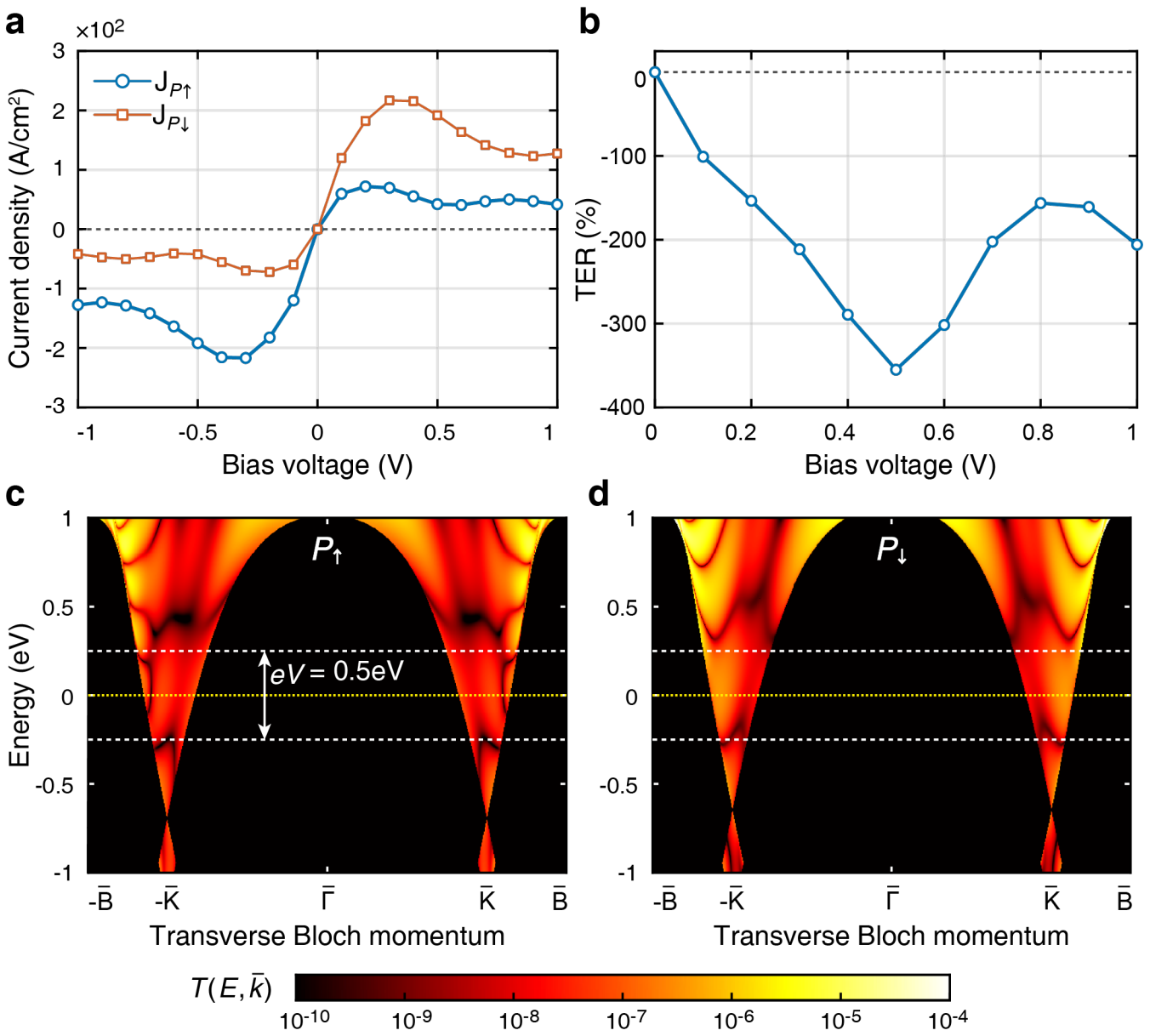

**Fig. 5 | Transport under nominal symmetric electron compensation of 0.03 e/C atom.** **a,** Current densities of the two polarization states. **b,** TER at positive bias $V$. **c,d,** Energy- and $\bar{k}$-resolved transmission spectra for $P_\uparrow$ and $P_\downarrow$ states at $V$ = 0.5 V. The white horizontal dashed lines delimit the 0.5 eV energy window and the yellow dotted line marks the zero-bias Fermi level.

The evolution of the transport characteristics with electron and hole doping is illustrated in Fig. S1 of the Supporting Information, which shows the calculated *I-V* curves for various doping concentrations, complementing the results in Figs. 4 and 5. At low doping concentrations, the *I-V* characteristics remain qualitatively similar to those of the undoped junction. With increasing electron doping, the current becomes progressively nonmonotonic, exhibiting NDC over certain bias ranges. At the same time, the relative current magnitudes for the two polarization states evolve, leading to a reversal of the TER sign at higher bias. At larger doping concentrations, the current maxima shift toward lower bias voltages, and the NDC becomes more pronounced. These trends highlight the importance of bias-dependent spectral overlap between the graphene electrodes in determining the nonlinear tunneling characteristics.

### 3.4. WKB Model

To interpret the doping-dependent transport in Figs. 4 and 5, we use a phenomenological tunneling model combining self-consistent electrostatics with the Wentzel-Kramers-Brillouin (WKB) approximation. The *h*-BN barrier separates two interfacial graphene regions, $L$ and $R$, whose screening charges shift their electrostatic potentials relative to the remote electrodes, $L_\infty$ and $R_\infty$. This defines the sequence $L_\infty$–$L$–*h*-BN–$R$–$R_\infty$, with the local band alignment determined self-consistently by the applied bias, polarization, and graphene quantum capacitance. The resulting *h*-BN barrier profile, $E_c(z)$, is approximated as linear across the barrier. Within an isotropic effective-mass description, the local decay constant $\kappa$ and barrier transmission $T$ are given by Equations (2) and (3), respectively.

$$\kappa(E,q,z) = \sqrt{\max\left[0, q^2 + \frac{2m}{\hbar^2}(E_c(z) - E)\right]}, \tag{2}$$

$$T(E,q) = \exp\left[-2\int_0^d \kappa(E,q,z)\,dz\right]. \tag{3}$$

Here $z$ is the coordinate normal to the graphene sheets, $d$ is the barrier thickness, $m$ is the effective barrier mass, and $q$ is the magnitude of the in-plane wave vector measured from a graphene valley. The current is obtained by integrating the overlap of the graphene spectral functions, weighted by the WKB transmission and the difference in reservoir occupations, over energy and in-plane momentum. Increasing bias therefore changes both the barrier transparency and the spectral overlap. Their competition can produce NDC and reverse the relative currents of the two polarization states. This model provides a qualitative interpretation of the DFT-NEGF results; its electrostatic equations, spectral functions, parameters, and numerical implementation are given in Section S2 of the Supporting Information.

Figure S2 shows the calculated *I-V* characteristics for nominal doping rate ranging from −0.05% to 2%, while Figure S3 shows the corresponding self-consistent band alignments at a representative bias voltage of 1 V. In the undoped and weakly doped junctions, the widening transport window dominates the bias dependence of the current. As the electron doping increases, the graphene Dirac points shift below the electrode electrochemical potentials, while enhanced polarization-charge screening reduces their relative displacement and the polarization-induced modulation of the barrier profile (Fig. S3). Under these conditions, the spectral overlap between the occupied and empty graphene states at matching energy and momentum becomes increasingly sensitive to the applied bias. At sufficiently large bias, the reduction in spectral overlap outweighs the effect of the widening transport window, leading to NDC and a shift of the current maxima toward lower bias voltages (Fig. S2).

The evolution of the band alignment with doping (Fig. S3) also provides insight into the reversal of the TER sign. At low doping, the polarization-dependent displacement of the graphene Dirac cones places different portions of their spectra within the transport window, favoring tunneling for upward polarization at sufficiently high positive bias. As doping increases, the Dirac points move below the transport window, changing the conditions for spectral matching between the electrodes. The resulting redistribution of spectral overlap, combined with the polarization-dependent barrier transparency, favors tunneling for downward polarization, thereby reversing the TER sign (Fig. S2).

Although the simplified WKB model does not quantitatively reproduce the DFT–NEGF results, it captures their essential qualitative features: the emergence of NDC, the shift of the current maxima toward lower bias voltages, and the reversal of the TER sign with increasing electron doping. These results identify the interplay between polarization-dependent barrier transparency and bias-dependent spectral matching of the graphene electrodes as the underlying mechanism governing nonlinear transport and voltage-controlled TER in symmetric graphene-based FTJs.

We also considered hole doping, for which the DFT-NEGF calculations show a rapid increase in current with bias (Fig. S1a–c). The WKB model predicts a similar trend (Fig. S2a), with the corresponding band alignment shown in Fig. S3a, but does not fully reproduce the DFT-NEGF response. Within the range examined, our results do not favor hole doping for realizing voltage-controlled TER in the present junction.

## 3.5. Experimental Considerations

Preserving the symmetry of the FTJ upon polarization reversal is essential for isolating the predicted finite-bias TER from conventional TER associated with inequivalent interfaces in an actual device. Polarization reversal in bilayer *h*-BN proceeds via interlayer sliding, and maintaining the local graphene/*h*-BN interface registries therefore requires one graphene electrode to slide together with its adjacent *h*-BN layer. Such co-sliding is plausible because the equilibrium graphene/*h*-BN registry minimizes the interfacial energy, providing a restoring force against relative displacement, while the van der Waals character of the stack allows lateral motion. Indeed, first-principles calculations for a related *h*-BN/graphene/*h*-BN heterostructure suggest cooperative sliding of graphene and an adjacent *h*-BN layer during polarization reversal [46]. Whether this occurs in the present four-layer junction will depend on the relative sliding barriers, lattice mismatch, domain structure, and mechanical pinning by contacts and encapsulation. If the graphene electrodes remain fixed during switching, their interface registries may change, producing an additional TER contribution that need not vanish in the linear-response regime.

Another important assumption is that each polarization orientation is retained throughout the bias sweep. The calculated currents describe transport through prescribed polar structures and do not account for electrically driven polarization reversal. For nondestructive readout of both polarization states, the applied voltage must remain below the switching threshold for the state disfavored by the electric field, for the relevant pulse duration and temperature. In a graphene/bilayer *h*-BN/graphene FTJ, Vareskic et al. estimated the coercive field of 0.44 V/nm [33]. This suggests that the bias range extending to 1 V in our calculations may exceed the nondestructive readout window of an experimental junction. However, the switching threshold is device dependent: domain-wall pinning, junction size, gating, temperature, and measurement time can affect it [29,32,33]. Moreover, due to the finite quantum capacitance of graphene, the applied electrochemical bias is not entirely dropped electrostatically across the ferroelectric barrier. Thus, a direct comparison of the applied voltage with a coercive field multiplied by the nominal barrier thickness is only approximate. Establishing the actual switching threshold for the lateral geometry requires separate measurements or calculations of polarization stability under bias.

From an experimental perspective, the predicted TER at lower biases is particularly relevant. The doped junction exhibits a substantial current contrast near 0.5 V, suggesting that carrier-density control may enable a useful readout signal at voltages below the switching threshold, although this must be verified for the actual device. The nominal doping of 0.03 e/C atom corresponds to a sheet density of approximately $1.1 \times 10^{14}$ $cm^{-2}$ for the modeled graphene lattice. Reaching this density can be demanding for conventional dielectric gates, but higher carrier densities have been achieved in graphene using electrolytic gating [47]. The other doping panels in Fig. S1 provide complementary information on the evolution of the response. Dual gates could be used to tune the carrier densities of both electrodes while minimizing externally imposed asymmetry. An additional consideration is rotational misalignment, disorder, and phonon-assisted tunneling which can weaken the calculated response.

## 4. Conclusions

Our first-principles transport calculations demonstrate that inequivalent electrodes or interfaces are not necessary for finite-bias TER in a lateral graphene/polar bilayer *h*-BN/graphene junction. Spatial inversion ensures identical linear-response conductances for opposite polarization states but permits a polarization-dependent nonlinear current. In the undoped junction, the calculated TER changes sign near 0.6 V and reaches approximately 350% at 1 V. Symmetric electron doping modifies both the magnitude and sign of the TER and produces NDC, with current maxima shifting toward lower bias as doping increases. Transmission calculations within a WKB model identify polarization-dependent barrier transparency and bias-dependent spectral matching between the graphene electrodes as the key ingredients governing these effects. Although the WKB model does not reproduce the first-principles results quantitatively, it captures the essential evolution of the nonlinear transport with doping. These findings establish bias and carrier density as complementary means of controlling TER without introducing structural asymmetry. Their experimental exploitation for nondestructive readout will require preserving the polarization state during measurement and controlling the interface registries and electrode alignment.

## Supporting Information

Supporting Information includes the doping-dependent current-voltage characteristics, the electrostatic and WKB tunneling model, and the calculated band alignments (Figures S1–S3).

## Acknowledgements

This work was supported by the U.S. Department of Energy, Office of Science, Basic Energy Sciences, under Award No. DE-SC0026103 and by the National Science Foundation through the University of Nebraska-Lincoln Materials Research Science and Engineering Center (MRSEC) under Award No. 2614708. Computational resources were provided by the Holland Computing Center at the University of Nebraska.

## Conflict of Interest

The authors declare no financial conflicts of interest.

## Data Availability Statement

The data supporting the findings of this study will be deposited in SANDY (Stewarding Nebraska Data), the University of Nebraska-Lincoln research data repository (https://sandy.unl.edu/). [DOI will be provided]

# TABLE OF CONTENTS

## Voltage-Controlled Tunneling Electroresistance in Symmetric Sliding Ferroelectric Tunnel Junctions

Kai Huang, Omar Taha, and Evgeny Y. Tsymbal*

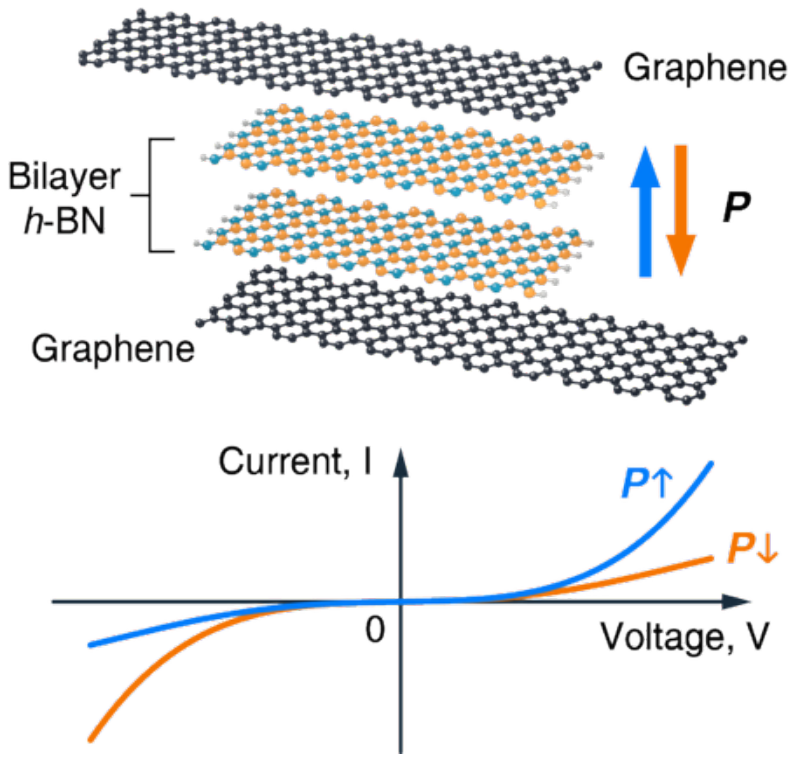

In a symmetric graphene junction with a polar bilayer of hexagonal boron nitride, the two polarization states have equal conductance at zero bias. At finite bias, their currents differ producing a voltage-dependent tunneling electroresistance (TER). First-principles calculations predict that the TER changes sign near 0.6 V in the undoped junction. Symmetric electrode doping enables further control of the voltage-dependent TER.